\documentclass[trackchanges,twocolumn,twocolappendix]{aastex701}

\shorttitle{Tracing Dark Matter with Accreted Stars}
\shortauthors{Zhu et al.}
\usepackage{fancyhdr}
\usepackage{amsmath}
\usepackage{hyperref}
\usepackage{lipsum}
\hypersetup{
    colorlinks=true,
    linkcolor=blue,
    filecolor=blue,      
    urlcolor=blue,
    citecolor=blue,
}
\usepackage{xcolor}
\allowdisplaybreaks
\usepackage{graphicx}
\usepackage{appendix}
\usepackage{lineno}
\makeatletter
\newcommand\footnoteref[1]{\protected@xdefthefnmark{\ref{#1}}footnotemark}
\makeatother
\usepackage[section]{placeins}
\usepackage{amssymb}
\usepackage{multirow}
\usepackage{booktabs}
\usepackage{float} 
\usepackage{subfigure}
\usepackage{natbib}
\usepackage[marginal]{footmisc}
\renewcommand{\thefootnote}{\arabic{footnote}}
\renewcommand{\thempfootnote}{\arabic{mpfootnote}}

\newcommand{\kms}{km\,s$^{-1}$}

\newcommand{\kpc}{\rm{kpc}}

\graphicspath{{./}{figures/}}
\begin{document}
\title{The merger mass ratio shapes the local radial velocity distributions of accreted stars and dark matter}
\author{Hai Zhu}
\email{dormant-eyes@sjtu.edu.cn}
\affiliation{Tsung-Dao Lee Institute, Shanghai Jiao Tong University, Shanghai 201210, People's Republic of China}
\affiliation{Department of Astronomy, School of Physics and Astronomy, Shanghai Jiao Tong University, 800 Dongchuan Road, Shanghai 200240, People's Republic of China}
\affiliation{State Key Laboratory of Dark Matter Physics, School of Physics and Astronomy, Shanghai Jiao Tong University, Shanghai 200240, People's Republic of China}
\affiliation{Key Laboratory for Particle Astrophysics and Cosmology (MOE) / Shanghai Key Laboratory for Particle Physics and Cosmology, Shanghai 200240, People’s Republic of China}
\affiliation{Institute of Astronomy, University of Cambridge, Madingley Road, Cambridge CB3 0HA, UK}
\author{Juntai Shen}
\email[show]{jtshen@sjtu.edu.cn}
\affiliation{Department of Astronomy, School of Physics and Astronomy, Shanghai Jiao Tong University, 800 Dongchuan Road, Shanghai 200240, People's Republic of China}
\affiliation{State Key Laboratory of Dark Matter Physics, School of Physics and Astronomy, Shanghai Jiao Tong University, Shanghai 200240, People's Republic of China}
\affiliation{Key Laboratory for Particle Astrophysics and Cosmology (MOE) / Shanghai Key Laboratory for Particle Physics and Cosmology, Shanghai 200240, People’s Republic of China}
\begin{abstract}
Tracing the local dark matter (DM) velocity distribution with accreted stars has been widely explored in numerical simulations and applied to observations. Using 693 N-body simulations of Gaia-Enceladus-Sausage (GES)-like mergers, we identify an important limitation of this approach: the radial velocity distributions $f(v_r)$ of accreted stars and DM in the solar-circle annulus ($r\in[6,10]~\mathrm{kpc}, |z|\leq2~\mathrm{kpc}$) can differ qualitatively, depending strongly on the satellite-to-host galaxy mass ratio ($m/M$). (1) For $m/M\gtrsim1$, both components are unimodal and approximately Gaussian. (2) For $1/6\lesssim m/M\lesssim1/2$, more than half of the simulations yield unimodal $f(v_r^{\ast})$ but bimodal $f(v_r^{\mathrm{dm}})$. (3) For $m/M\lesssim1/8$, both are bimodal. Through analytical arguments and test-particle simulations, we attribute the bias and the mass-ratio dependence to two effects: more massive satellites phase-mix faster owing to their larger velocity dispersions, while dynamical friction drags their debris toward low radial actions, more efficiently for the concentrated stellar disk than for the diffuse DM halo. The unimodal and bimodal signatures arise from a radial range cut through the chevron-shaped, wrapped phase-mixing sequences in the $(r,v_r)$ plane. We also find that neither boosting stellar particles nor applying a Gaussian convolution to $f(v_{r}^{\ast})$ corrects the bias at intermediate $m/M$, and this limitation must be accounted for when tracing the local DM velocity distribution with stellar tracers. Because the observed GES stellar $f(v_r)$ is bimodal, our simulations set an upper mass-ratio limit of $m/M\sim1/3$, and strongly favor $m/M\lesssim1/8$, which produces bimodal $f(v_r^{\ast})$.

\end{abstract}

\section{Introduction}
\label{sec:intro}


Several direct detection experiments are currently operating around the world to search for the recoil signals of a collision between a target nucleus and dark matter (DM) particles. In these experiments, both the density and velocity distributions of the local DM are essential inputs to calculate the differential scattering rates and the detection limit curves \citep[e.g.,][]{Lewin_1996, Frandsen_2012, Bhattacharjee_2013, Fairbairn_2013, Green_2017}. The local DM density has been extensively assessed through the analysis of the local stellar kinematics and the Galactic rotation curve \citep[e.g.,][]{Salucci_2010, Fabrizio_2013, Xia_2016, Hagen_2018, Huang_2016, de_Salas_2019, Eilers_2019, Guo_2020, Guo_2022, Guo_2024, Zhou_2023, Ou_2024}. Meanwhile, the DM velocity distribution is usually assumed to follow the Maxwell-Boltzmann distribution in the context of the Standard Halo Model (SHM) \citep{Drukier_1986, Freese_1988}. Nevertheless, the local DM velocity distribution could be influenced by merger events and recent interactions with satellites \citep{Necib_2019, Donlon_2022, Besla_2019, Maity_2023, smithorlik_2023, Donaldson_2022, Evans_2019, Zhu_2024}. 


A possible approach to deriving the local DM velocity distribution from observations is to trace it with the kinematics of accreted stars in the solar neighborhood. In the $\Lambda$CDM paradigm, the Milky Way halo is built up from a hierarchical merger of smaller satellites \citep{WR_1978}. Accreted stars, remnants of past galactic mergers and accretion events serve as valuable tracers of the merger and accretion history. These stars, having originated from disrupted satellite galaxies, possibly share similar orbital properties with the dark matter particles that were accreted alongside them, thus leading to correlations between their velocity distributions.

Such correlations have been found in some numerical simulations \citep{Herzog_2018a, Lisanti_2015, Necib_2019b}. The velocity distributions of the DM and stars accreted from the oldest mergers, which formed the virialized halo and mixed well in both configuration and kinematic phase space, correlate well in the \texttt{Eris} hydrodynamic simulations \citep{Herzog_2018a}. On the other hand, the DM accreted from younger mergers, which remained as debris flows and streams, can be traced with more metal-rich stars, as illustrated in the \texttt{Via Lactea} simulations and \texttt{FIRE-2} simulations \citep{Lisanti_2015, Necib_2019b}. The robustness of these correlations has been analyzed in \citet{Necib_2019b}. Such correlations hold for two simulated hosts with different merger histories in the FIRE-2 simulations. Based on the correlations and the assumption that $f(\boldsymbol{v}_{i}^{\ast})=f(\boldsymbol{v}^{\mathrm{dm}}_{i})$ ($i$ indicates components accreted from different mergers), \citet{Herzog_2018b}, \citet{Necib_2019} and \citet{Zhu_2024} built local DM velocity distributions with different stellar tracers, finding significant deviations from the SHM.

However, how to build the local DM velocity distribution remains debated. The correlations between local DM and accreted stars exist for those accreted from luminous satellite galaxies. Nevertheless, a non-negligible fraction of the DM of Milky Way-like galaxies originates from dark/unresolved halos or smooth accretion events, as demonstrated in \citet{Wang_2011} and \citet{Necib_2019b}. We would not expect any correlations between accreted stars and DM in this case. This limitation is one of the main reasons why the old, metal-poor stars and DM show a weak correlation in the velocity distributions in \texttt{Auriga} simulations \citep{Bozorgnia_2019}. Using \texttt{TNG50} simulations, \citet{Shpigel_2026} indicated that DM accreted from old mergers plus that from non-luminous accretion is consistent with the SHM, and DM accreted from younger mergers reveals larger velocity dispersions than accreted stars. They also found that applying a kinematic boost based on the difference between accreted stars and DM to the stellar distributions yields good recovery of the DM distributions. Additionally, \citet{Folsom_2025} demonstrated that the local DM velocity distribution is consistent with the SHM, after applying a scaling procedure to the Milky Way-like galaxies in \texttt{TNG50} simulations to match the mass of the Milky Way. Moreover, \citet{Zhang_2026} found that DM not associated with luminous mergers can be described by generalized Gaussian distributions and developed a parameterized, redshift-dependent Gaussian convolution utilizing \texttt{FIRE-2} simulations that aligns the median and dispersion of the velocity distributions simultaneously.

In this work, we focus on tracing DM accreted from luminous galaxies. In previous studies, the tracing and correction methods rely on the assumption that the velocity distributions of accreted stars and DM have similar shapes. Nevertheless, utilizing 693 N-body simulations from \citet{Chen_2026}, which mimic the Gaia-Enceladus-Sausage-like \citep[GES;][]{Helmi_2018, Belokurov_2018b} mergers, we find a fundamental bias: the local stellar radial velocity distribution $f(v_{r})$ is Gaussian-like unimodal, but that of DM is bimodal for mergers with satellite-to-host galaxy mass ratios of $1/6\leq m/M\leq1/2$. More than half of the simulations with mass ratios in this range reveal such a bias, while the rest of them do not. With analytical calculations and test-particle simulations, we conclude that such a bias originates from the different radial phase mixing histories and dynamical friction of stars and DM. More importantly, it cannot be corrected with previous methods and indicates a significant limitation of tracing the local DM velocity distribution with accreted stars.

This paper is organized as follows: Section~\ref{Sec2: N-body Simulations} gives an overview of the N-body simulations and scaling procedure used in this work. In Section~\ref{Sec3: Main Results}, we present the main results, including the bias between $f(v_{r})$ of accreted stars and DM in the solar-circle (an annulus region with $r \in [6, 10]~\mathrm{kpc}, |z| \leq 2~\mathrm{kpc}$) and how previous correction methods fail. Section~\ref{Sec4: Radial Phase Mixing} explains the bias from the perspective of radial phase mixing and dynamical friction. A summary is presented in Section~\ref{Sec5: Conclusion}.

\section{N-body Simulations}
\label{Sec2: N-body Simulations}

\subsection{Model Setups}
\label{Sec2.1: Model Setups}
\begin{deluxetable*}{cccccccccccc}[t]
\centering
\tablecaption{Varying merger parameters used in N-body simulations.}
\label{Table 1: Merger Parameters}
\tablewidth{0pt}
\setlength{\tabcolsep}{4.1mm}{
\tablehead{
\colhead{Parameter}&\colhead{}&\colhead{}&\colhead{}&\colhead{}&\colhead{}&\colhead{Value}&\colhead{}&\colhead{}&\colhead{}&\colhead{}&\colhead{}}
\startdata
$m/M$ &$1$&  $1/2$ & $1/3$ & $1/4$ & $1/5$ & $1/6$ & $1/8$ &$1/10$ &$1/20$&$\dots$&$\dots$\\
$b$ ({\kpc})&$-100$&  $-80$ & $-60$ & $-40$ & $-20$ & $0$ & $20$ &$40$ &$60$&$80$&$100$\\
$\theta_{i}$ (deg)&$0$&  $15$ & $30$ & $45$ &$60$& $75$ & $90$ & $\dots$& $\dots$& $\dots$& $\dots$ \\
\enddata}
\end{deluxetable*}
The 693 N-body simulations mimic GES-like mergers, each consisting of a single satellite merging with the Milky Way, varying three parameters: (1) the mass ratio $m/M$, (2) the impact parameter $b$ and (3) the inclination angle $\theta_{i}$. The Milky Way includes a Navarro-Frenk-White \citep[NFW;][]{Navarro_1997} DM halo with a virial mass $M_{\mathrm{vir}}=10^{12}~M_{\odot}$ and a scale radius $a=20~{\kpc}$, and a quasi-isothermal disk \citep{Vasiliev_2018} with a disk mass $M_{d}=5\times10^{10}~M_{\odot}$, a scale radius $R_{d}=2.5~{\kpc}$, a scale height $z_{d}=0.25~{\kpc}$ and a radial velocity dispersion at the center $\sigma_{R,0}=100~${\kms}. We run the simulations using \texttt{gadget-4} \citep{Springel_2021} for $10$~Gyr, with 1 million particles for each component of the Milky Way. The satellite is modeled with the same components as the Milky Way, with different $m/M$. The size and number of particles of the satellite are scaled by $(m/M)^{1/3}$ and $m/M$, which can be found in \citet{Chen_2026}. The simulations use softening lengths of $100$~pc for the DM particles and $25$~pc for the stellar particles, in both the host galaxy and the satellite.

\begin{figure}[t]
\centering
\includegraphics[width=\columnwidth]{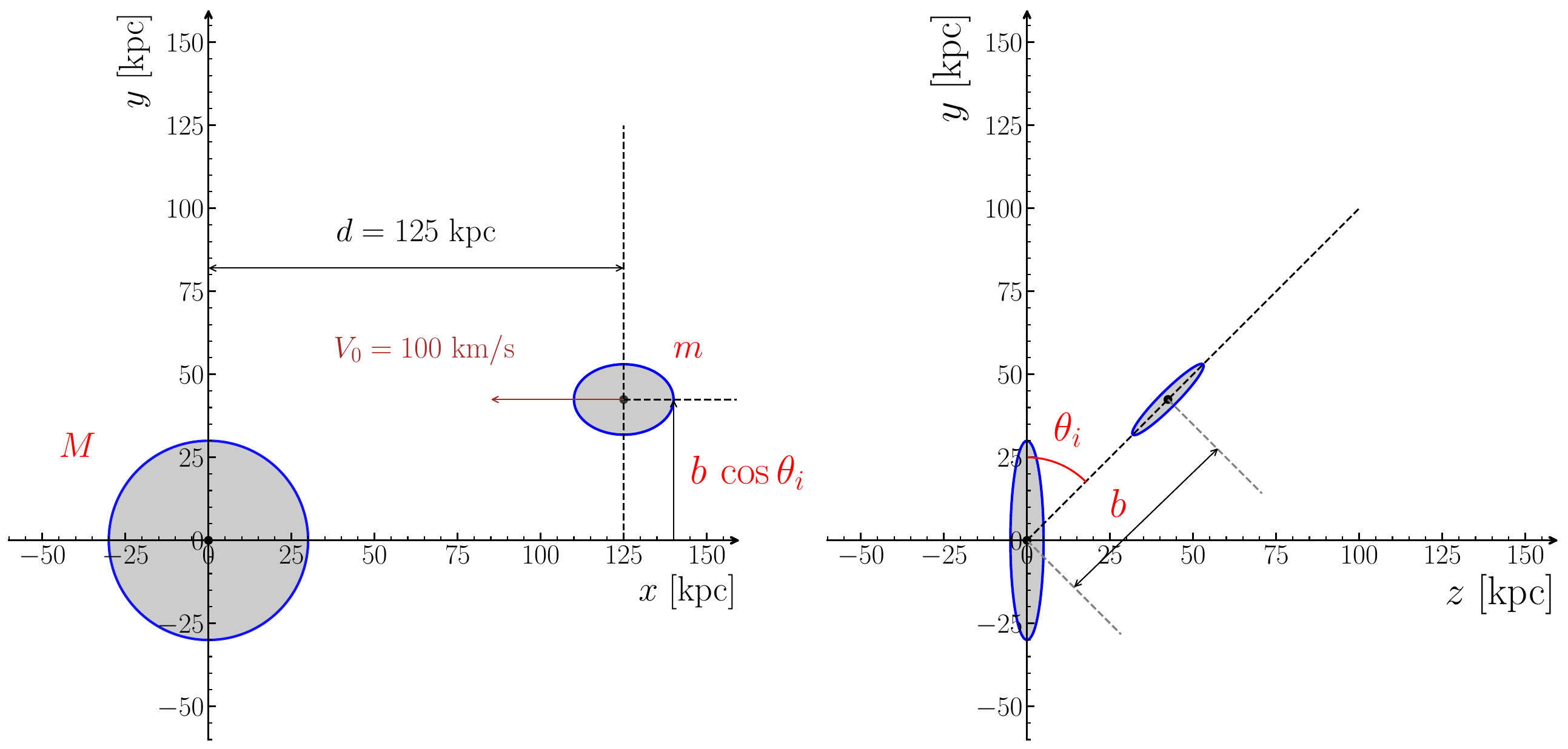}
\caption{The initial merger orbit setups: the satellite has an initial position $125~{\kpc}$ along the $x$ axis, and an initial velocity $100~${\kms} toward the negative $x$ axis. The impact parameter $b$ and the inclination angle $\theta_{i}$ of the orbit are also indicated. The satellite's disk plane is implicitly aligned with the orbital plane.}
\label{Figure 1: Initial Orbits}
\end{figure}

The merger parameters are listed in Table~\ref{Table 1: Merger Parameters}, and the initial setups of the orbits are presented in Figure~\ref{Figure 1: Initial Orbits}. We place the satellite initially at $\boldsymbol{p_0}$ = $(125~{\kpc}, b\cos \theta_{i}, b\sin \theta_{i})$ with an incident velocity $\boldsymbol{v_{0}}$ = $(-100, 0, 0)$~{\kms}, which is chosen to ensure that the merger occurs on a radially biased orbit. Additionally, the satellite's disk plane is implicitly aligned with the orbital plane. To understand the shape of the orbit better, we calculate the circularity $\lambda=\boldsymbol{L_{\perp}}/\boldsymbol{L_{\mathrm{circ}}}$, where $\boldsymbol{L_{\perp}}$ is the angular momentum of the satellite perpendicular to the orbit plane and $\boldsymbol{L_{\mathrm{circ}}}$ is the angular momentum of a mass point at the same position as the satellite with a pure circular orbit coinciding with the orbit plane. Therefore, the circularity can be written as $\lambda=100\times b/(v_{\mathrm{circ}}(r_{0})\times r_{0})\in[-0.4,0.4]$, where $r_{0}=\|\boldsymbol{p_{0}}\|$. For positive $b$, the orbit is prograde; and for negative $b$, the orbit is retrograde.

\subsection{Scaling Procedure}
\label{Sec2.2: Scaling Procedure}
To match the observed solar vicinity, we scale the simulated galaxies at the final snapshot by aligning the enclosed mass within the Galactocentric cylindrical radius $R_{0}=8.3~{\kpc}$ \citep{Gravity_2021, Gravity_2024}. With $v_{0}=238~${\kms} \citep{SR_2012}, we can compute the enclosed mass of the Milky Way $M_{0}=M(R<R_{0})\approx v_{0}^2R_{0}/G=1.09\times10^{11}~M_{\odot}$. For each galaxy, we use the \texttt{Agama} package \citep{Vasiliev_2018} to compute the potential and find the radius $R_{0}^{\prime}$ where $M(R<R_{0}^{\prime})=M_{0}$. Then the scaled coordinates and velocities can be written as:

\begin{equation}
    \boldsymbol{r}_{\mathrm{scaled}}=\boldsymbol{r}\times R_{0}/R_{0}^{\prime},~\boldsymbol{v}_{\mathrm{scaled}}=\boldsymbol{v}\times\sqrt{R_{0}^{\prime}/R_{0}}.
\label{Eq1: Scaled Pos and Vel}
\end{equation}

Figure~\ref{Figure 11: R0'/R0 as a function of m/M} in Appendix~\ref{App: R0 scaling} shows how $R_{0}^{\prime}/R_{0}$ depends on $m/M$: $R_{0}^{\prime}$ decreases approximately linearly with $m/M$. We only use the cylindrical radius to scale the galaxies. All of the coordinates and velocities are handled in Galactocentric spherical coordinates $(r,\theta,\phi)$ hereafter. 
\section{Main Results}
\label{Sec3: Main Results}

\subsection{Bias between Radial Velocity Distributions of Stars and DM}
\label{Sec3.1: Bias between Radial Velocity Distributions of Stars and DM}
We compute the radial velocity distributions of stellar and DM particles of the satellite within the solar-circle at the final snapshot of each simulation using the scaling procedure described in Section~\ref{Sec2.2: Scaling Procedure}. We classify the 693 simulations into four populations based on the peaks in the stellar and DM radial velocity distributions $f(v_{r})$: 
\begin{tabular}{@{}c@{\hspace{1em}}l@{}}
(I)   & both distributions are unimodal; \\
(II)  & unimodal $f(v_{r}^{\ast})$ and bimodal $f(v_{r}^{\mathrm{dm}})$; \\
(III) & bimodal $f(v_{r}^{\ast})$ and unimodal $f(v_{r}^{\mathrm{dm}})$; \\
(IV)  & both distributions are bimodal.
\end{tabular}

\begin{figure*}[t]
\centering
\includegraphics[width=\textwidth]{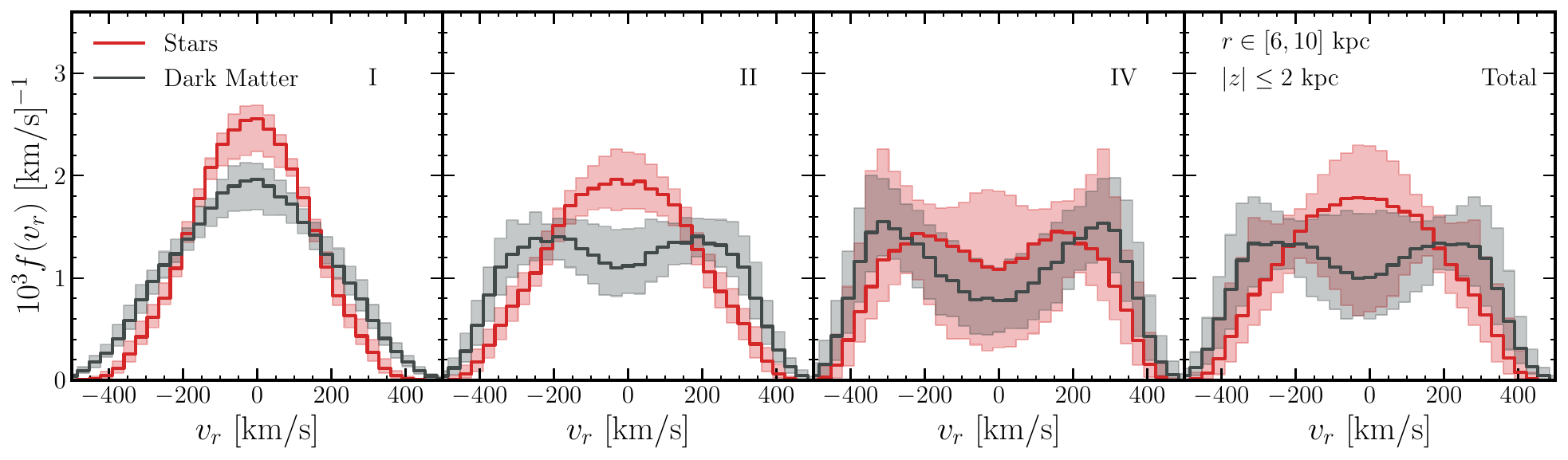}
\caption{Radial velocity distributions of accreted stellar (red) and DM (gray) particles in the solar-circle with the scaling procedure. The solid lines and shades represent the medians and 16th--84th percentiles calculated for different populations, respectively.}
\label{Figure 2: Radial Velocity Distributions}
\end{figure*}

The peak identification is performed on kernel-density estimates (KDEs) of the velocity distributions. The width of the smoothing kernel is $25$~{\kms}. We assess the robustness of this classification in two ways. First, we vary the KDE bandwidth from $15$ to $50$~{\kms} and measure the fraction of parameter choices that reproduce the fiducial classification: the median stability over all simulations is $0.98$, and for $86\%$ of the simulations the stability averaged over the stellar and DM components exceeds $0.8$. Second, we bootstrap-resample the stellar and DM particles 100 times for each simulation and repeat the classification: the fiducial labels are recovered with a median confidence of $1.0$, and for $94\%$ of the simulations the confidence averaged over the two components exceeds $0.9$. Restricting the sample to the $\sim83\%$ of simulations that pass both criteria leaves the population fractions essentially unchanged. In particular, Population~II still dominates at intermediate mass ratios, with the largest reclassifications occurring near the Population~I--II boundary at $m/M\sim1/2$, where the classification is most marginal.

With the classification criteria, the number of simulations belonging to each population is shown in Table~\ref{Table 2: Population Information}, and Figure~\ref{Figure 2: Radial Velocity Distributions} displays the comparison between $f(v_{r}^{\ast})$ and $f(v_{r}^{\mathrm{dm}})$ for Populations~I, II, and IV, and all simulations. Population~III is not considered due to the nearly vanishing number of simulations. 

\begin{deluxetable}{cccccc}[h]
\centering
\tablecaption{Number of simulations belonging to each population with and without the scaling procedure.}
\label{Table 2: Population Information}
\tablewidth{0pt}
\setlength{\tabcolsep}{4mm}{
\tablehead{
\colhead{}&\colhead{I}&\colhead{II}&\colhead{III}&\colhead{IV}&\colhead{Total}}
\startdata
Scaled &$102$&  $238$ & $1$ & $352$ & $693$\\
Unscaled &$87$&  $196$ & $2$ & $408$ & $693$
\enddata}
\end{deluxetable}

For Population~I, both $f(v_{r}^{\ast})$ and $f(v_{r}^{\mathrm{dm}})$ exhibit Gaussian-like profiles, with the DM showing a larger velocity dispersion. A qualitatively similar difference persists for Population~IV, where the distributions are bimodal. Notably, the galaxies in Population~II, which contribute $\sim1/3$ of the whole sample, present unimodal $f(v_{r}^{\ast})$ but bimodal $f(v_{r}^{\mathrm{dm}})$. Moreover, for some galaxies ($\sim20\%$) in Population~IV, the stellar distributions have an extra peak around $v_{r}=0$, while we label them as bimodal. The key assumption of previous correction methods, i.e., that the stellar and DM distributions share a similar shape, only holds for Populations~I and IV.

\begin{figure*}[t]
\centering
\includegraphics[width=\textwidth]{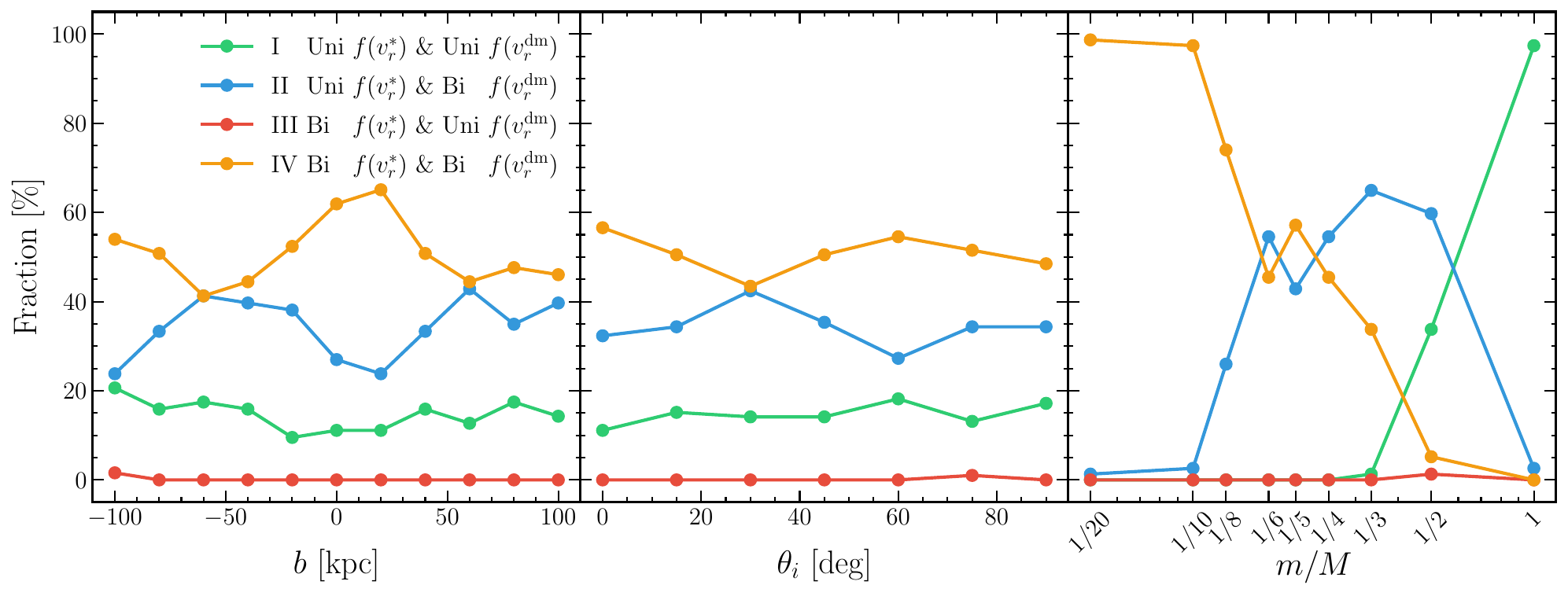}
\caption{The fractions of Populations I (green), II (blue), III (red), and IV (orange) as functions of the impact parameter $b$ (left), the inclination angle $\theta_{i}$ (middle), and the mass ratio $m/M$ (right). The $x$-axis of the right panel is logarithmically scaled for improved visualization.}
\label{Figure 3: Population Transition}
\end{figure*}

Figure~\ref{Figure 3: Population Transition} illustrates the fractions of each population as functions of the impact parameter $b$, inclination angle $\theta_{i}$, and mass ratio $m/M$ in the left, middle, and right panels, respectively. The population fractions are largely independent of $b$ and $\theta_{i}$. However, satellites with small $b$ (i.e., more radial orbits) are more likely to belong to Population~IV. In contrast, the mass ratio $m/M$ has a significant influence. Generally, the fraction of Population~IV decreases as $m/M$ increases, while that of Population~I increases. Furthermore, for intermediate mass ratios ($1/6 \leq m/M \leq 1/2$), galaxies are dominated by Population~II.

We attribute this result to radial phase mixing. Specifically, the bimodal feature of $f(v_{r})$ arises from incomplete phase mixing, whereas the unimodal distribution corresponds to well-mixed debris. A detailed demonstration is provided in Section~\ref{Sec4: Radial Phase Mixing}. Because the unimodal/bimodal character depends on where the radial range cut intersects the chevron arms, the exact population fractions are sensitive to the usually adopted radial range $r \in [6, 10]$~kpc, and we also test a different range, $r\in[7.5,10]$~kpc, as adopted in \citet{Necib_2019} and \citet{Zhu_2024}. However, the qualitative dependence on $m/M$, $b$ and $\theta_{i}$ is consistent and robust, because both ranges lie in the solar vicinity. The inclination angle $\theta_{i}$ governs the tilt of the orbital plane relative to the Galactic mid-plane, thereby altering the ratio between $v_{\phi}$ and $v_{\theta}$. Consequently, its impact on the radial distributions is negligible. The circularity of the initial satellites' orbits increases monotonically with the impact parameter. The radial action $J_{r}$, defined as the area of the radial surface of section, is larger for smaller values of $b$. Therefore, the chevrons are wider, facilitating the emergence of a bimodal radial velocity distribution $f(v_{r})$. This explains the presence of a bump at $b \sim 0$. 

We also compare the population fractions of the scaled and unscaled galaxies. The scaling procedure has only minor impacts: the overall trends are the same, and the only notable change is at $m/M=1/3$, where the fractions of Populations~II and IV switch. The same mechanism also explains why the scaling procedure has little impact on our results. By construction, the scaling shifts all particle radii by a factor $R_{0}/R_{0}^{\prime}$, moving the debris slightly relative to the fixed radial cut. Where a population is nearly saturated: Population~IV at $m/M\lesssim1/8$ or Population~I at $m/M\gtrsim1/2$, the peak classification of each simulation lies far from the decision boundary, and a small radial shift changes nothing. Only near the population transitions, where the classification is marginal, can simulations be moved across the boundary. As a result, the qualitative trends with $m/M$, $b$ and $\theta_{i}$ are unaffected. We therefore present only the scaled case in Figure~\ref{Figure 3: Population Transition}.

The dependence on the mass ratio arises from two factors. First, a more massive satellite exhibits a larger velocity dispersion, leading to a broader distribution in radial phase space. This accounts for the result that satellites with smaller mass ratios show bimodal distributions, whereas those with larger mass ratios display unimodal distributions. Second, dynamical friction is more significant for stellar particles than for DM. Consequently, a larger fraction of accreted stars is confined to the inner region of the Milky Way, such as the solar-circle considered here. This explains why $f(v_{r}^{\mathrm{dm}})$ first exhibits bimodality as the mass ratio decreases.


\subsection{Results of Correction}
\label{Sec3.2: Results of Correction}

We test the correction methods mentioned in \citet{Shpigel_2026} and \citet{Zhang_2026} (hereafter S26 and Z26).

S26 applied a simple boost to the stellar particles based on the difference in velocity dispersions compared with DM particles. The boosted stellar velocity $v_{i}^{b}$ ($i=r,\theta,\phi$) can be written as follows:

\begin{equation}
\begin{split}
    v_{i}^{b}&=\frac{\Delta\sigma}{\sigma_{i}^{\ast}}(v_{i}^{\ast}-\bar v_{i}^{\ast})+v_{i}^{\ast},\\
    \Delta\sigma&=\frac{1}{3}\sum_{i}(\sigma_{i}^{\mathrm{dm}}-\sigma_{i}^{\ast}),
\label{Eq2: S26 Correction}
\end{split}
\end{equation}
which increases the velocity dispersion of stellar particles but does not change the mean value, i.e., keeps the position of peaks but increases the width. 

\begin{figure*}[t]
\centering
\includegraphics[width=\textwidth]{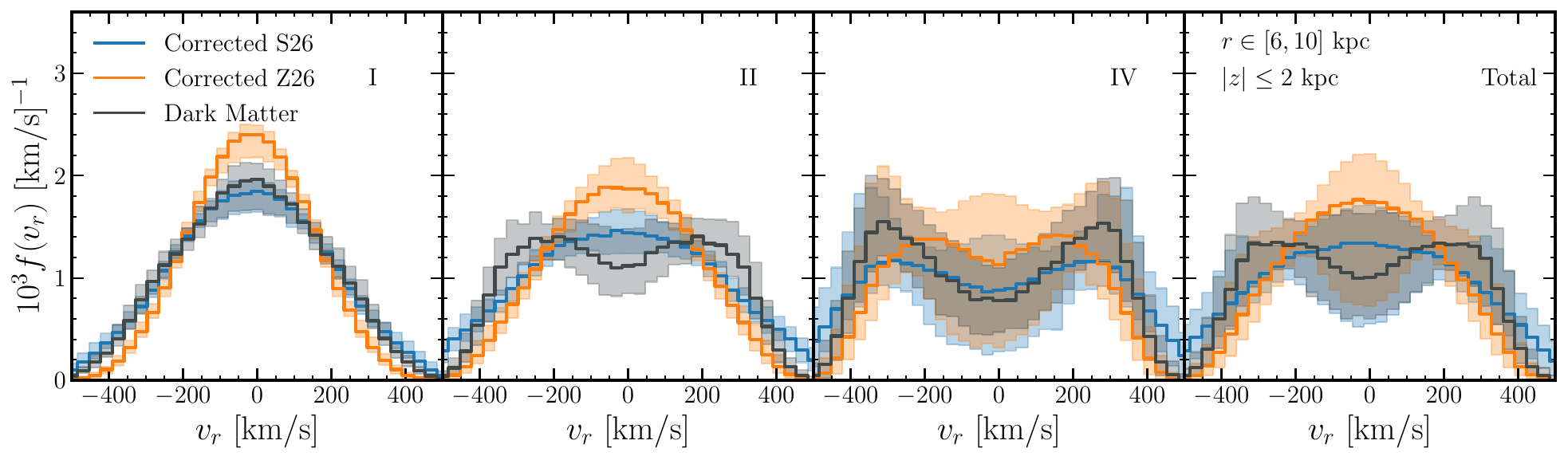}
\caption{Corrected radial velocity distributions of accreted stars (orange for S26 and blue for Z26) in the solar-circle with the scaling procedure. The solid lines and shades represent the medians and 16th--84th percentiles calculated for different populations, respectively. The DM distributions are presented as gray lines and shades for comparison.}
\label{Figure 4: Corrected Radial Velocity Distributions}
\end{figure*}

Z26 developed a more general method using a Gaussian convolution, which changes the position and width of peaks at the same time. This approach is applied to the velocity distribution directly, rather than changing the velocity of individual particles. The general form is as follows:

\begin{equation}
    f(v_{i}^{\ast})^{\prime}=f(v_{i}^{\ast})~\ast~\mathcal{N}(\mu_{i},\sigma_{i}(z)),
\label{Eq3: Z26 Correction}
\end{equation}
where $\mu_{i}$ and $\sigma_{i}$ are the parameters of the Gaussian convolution kernel. As illustrated in Z26, $\sigma_{i}(z)$ is a function of redshift $z$, but in this work, we do not consider it for N-body simulations. 

We apply the \texttt{emcee} \citep{Foreman_Mackey_2013} package to perform Markov-chain Monte Carlo (MCMC) inference to find the posterior distributions of $\mu_{i}$ and $\sigma_{i}$ for each simulation. The likelihood function is defined as follows:

\begin{equation}
\begin{split}
    \mathcal{L}_{i}(f(v_{i})|\Theta)&=-\log\left[\frac{W(f(v_{i}^{\ast})^{\prime},f(v_{i}^{\mathrm{dm}}))}{MAD(v_{i}^{\ast})}\right],\\
    W(f(v_{i}^{\ast})^{\prime},f(v_{i}^{\mathrm{dm}}))&=\int_{-\infty}^{\infty}|F(v_{i}^{\ast})^{\prime}-F(v_{i}^{\mathrm{dm}})|dv_{i},
\label{Eq4: Likelihood Z26}
\end{split}
\end{equation}
where $W(f(v_{i}^{\ast})^{\prime},f(v_{i}^{\mathrm{dm}}))$ is the Wasserstein distance and $MAD(v_{i}^{\ast})$ is the mean absolute deviation of the stellar particles. As a result, the MCMC procedure seeks a pair of $(\mu_{i},\sigma_{i})$ with the minimum distance between $f(v_{i}^{\ast})^{\prime}$ and $f(v_{i}^{\mathrm{dm}})$.

The corrected radial velocity distributions are shown in Figure~\ref{Figure 4: Corrected Radial Velocity Distributions}. The radial velocity distributions corrected via the S26 method align more closely with the DM distributions than those corrected by the Z26 method. However, neither method adequately corrects the stellar distributions for Population~II, implying that caution is required when tracing DM distributions using accreted stars. The failure of the Z26 Gaussian convolution is partly tied to our choice of the Wasserstein distance as the optimization metric. A metric that more strongly penalizes missing modes might yield different results, but it would not change the fundamental shape mismatch between a unimodal stellar distribution and a bimodal DM distribution.

\subsection{Connection to Observations}
\label{Sec3.3: Connection to Observations}

The unimodal/bimodal feature of $f(v_r)$ offers a way to link our simulations with observations. The radial velocity distribution of the GES stellar debris in the solar neighborhood has been shown to be bimodal using various tracers \citep[e.g.,][]{Necib_2019, Wu_2022, Zhu_2024}. Since this bimodality vanishes at approximately $m/M=1/2$ in our simulations, the mass ratio of the GES progenitor has an upper limit of $m/M\approx1/3$. Owing to the discrete mass ratios of our simulations, the true upper limit may lie between $1/3$ and $1/2$. Our results also predict the radial velocity distribution of the local GES DM debris. Given the rarity of Population~III in our simulations, the bimodal stellar radial velocity distribution implies a bimodal DM distribution, since the unimodal DM distribution is unlikely.
\section{Radial Phase Mixing}
\label{Sec4: Radial Phase Mixing}

\subsection{Analytical Model of Radial Phase Mixing}
\label{Sec4.1: Analytical Model of Radial Phase Mixing}
We follow the framework in \citet{Binney_2008} to derive the orbits in the isochrone potential \citep{Henon_1959, Eggen_1962}, in which all the orbits can be computed analytically. We use the isochrone potential as an illustrative integrable model: it captures the qualitative phase-mixing behavior relevant to the N-body simulations, but it is not intended to reproduce quantitatively the NFW+disk potential used there. The isochrone potential has the form
\begin{equation}
    \Phi(r)=-\frac{GM}{b_{\rm iso}+\sqrt{b_{\rm iso}^2+r^2}},
    \label{Eq5: Isochrone Potential}
\end{equation}
where $M$ is the virial mass and $b_{\rm iso}$ is the scale length. 

\begin{figure*}[t]
\centering
\includegraphics[width=\linewidth]{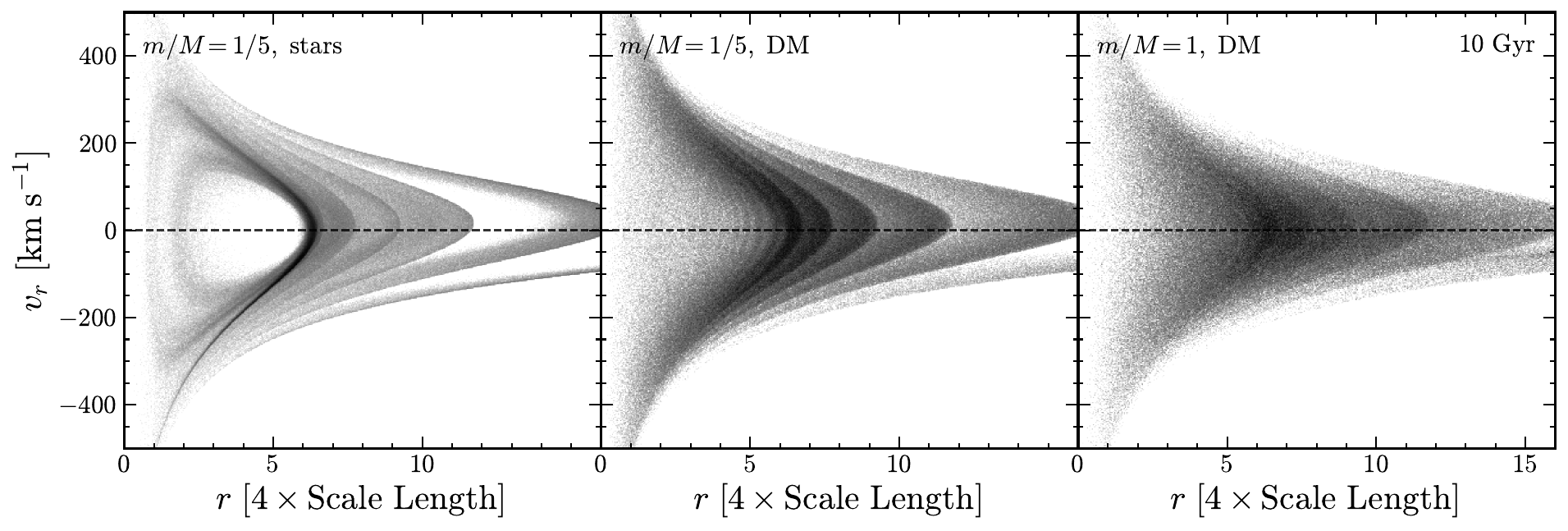}
\caption{Number density distributions in radial phase space for the test-particle simulations at the final snapshot, where the horizontal dashed line indicates $v_{r}=0$. Left: the stellar component of the satellite with $m/M=1/5$; Middle: the DM component of the satellite with $m/M=1/5$; Right: the DM component of the satellite with $m/M=1$. The unit of radius is four times the scale length of the rigid isochrone potential (20~{\kpc}).}
\label{Figure 5: Illustration of Radial Phase Mixing Sequences}
\end{figure*}
\begin{figure*}[t]
\centering
\includegraphics[width=\linewidth]{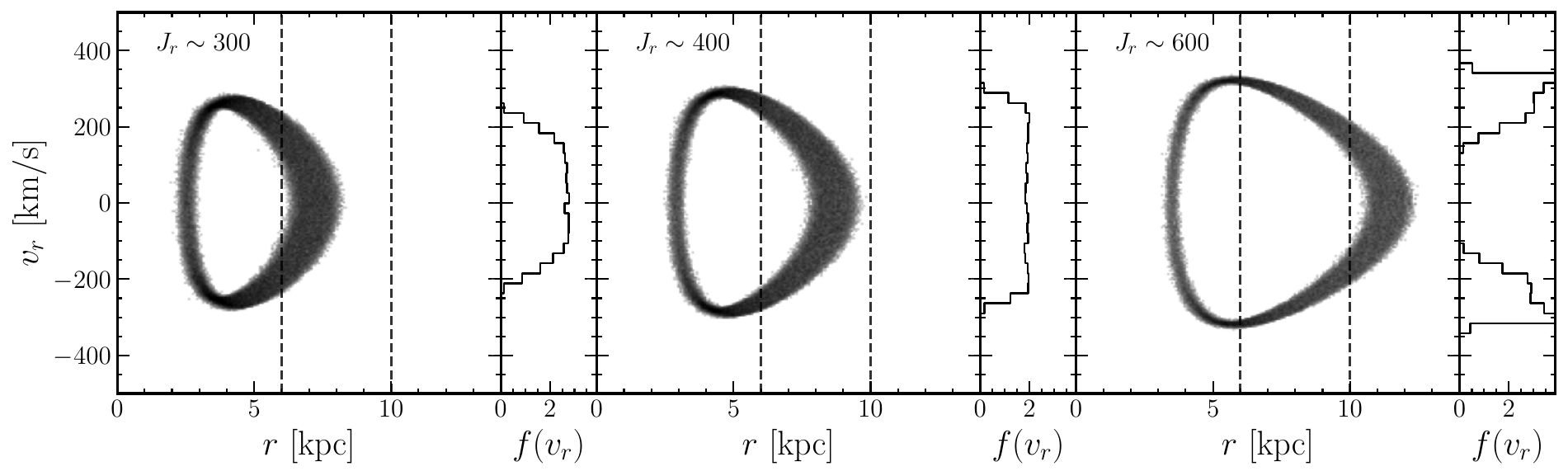}
\caption{The number density distributions in the radial phase space for particles with different $J_{r}$, and the corresponding radial velocity distributions of the particles in the solar-circle. The vertical dashed lines represent the radial range cut.}
\label{Figure 6: Chevrons with Different Radial Action}
\end{figure*}

The motion of quasi-periodic orbits is best described by actions $\boldsymbol{J}=({J_{r}, J_{\theta}, J_{\phi}})$ and the corresponding canonical angle variables $\boldsymbol{\theta}=({\theta_{r}, \theta_{\theta}, \theta_{\phi}})$. Hamilton's equations for the actions and angles read
\begin{flalign}
    &\dot J_{i}=-\frac{\partial H}{\partial\theta_{i}}=0,&\\
    &\dot \theta_{i}=\frac{\partial H}{\partial J_{i}}=\Omega_{i},&
    \label{Eq6: Actions-Angles}
\end{flalign}
where $H$ is the Hamiltonian and $\Omega_{i}$ are the fundamental frequencies of motion. In this work, we mainly consider the radial motion ($J_{r}, \theta_{r}$), which can be expressed by a variable $\eta$ as follows:

\begin{flalign}
&s\equiv1+\sqrt{1+r^{2}/b_{\rm iso}^{2}}=2+\frac{c}{b_{\rm iso}}(1-e\cos\eta),&
\label{Eq7: Radial Motion1}
\end{flalign}
\begin{flalign}
&c\equiv\frac{GM}{-2H}-b_{\rm iso},&\\
&e^{2}\equiv1-\frac{L^{2}}{GMc}\left(1+\frac{b_{\rm iso}}{c}\right),&\\
&\theta_{r}=\eta-\frac{ec}{c+b_{\rm iso}}\sin\eta\equiv\theta_{r,0}+\Omega_{r}\times t,&\\
&J_{r}=\left[\frac{(GM)^2}{\Omega_{r}}\right]^{1/3}-\frac{1}{2}\left(L+\sqrt{L^2+4GMb_{\rm iso}}\right),&\\
&\Omega_{r}=\frac{(-2E)^{(3/2)}}{GM},&\\
&v_{r}=\sqrt{2[E-\Phi(r)-L^{2}/r^{2}]},&
\label{Eq8: Radial Motion2}
\end{flalign}
where $L\equiv L_{\theta}+|L_{z}|$ is the total angular momentum and $\theta_{r,0}$ is the initial radial phase of each particle. 
 
In the isochrone potential, energy and azimuthal angular momentum ($L_{z}=J_{\phi}$) are conserved as two integrals of motion. Therefore, each particle travels along a fixed trajectory in the radial phase space. \citet{Quinn_1984} defined the number of wraps at the time $t$ for the wrapped radial phase mixing sequence as follows:

\begin{equation}
    N=\frac{t}{2\pi}(\Omega_{r,\max}-\Omega_{r,\min}),
    \label{Eq9: Number of Wraps}
\end{equation}
from which we can also define a radial phase mixing rate as follows:

\begin{equation}
    \eta_{r}=N/t=\frac{1}{2\pi}(\Omega_{r,\max}-\Omega_{r,\min})\propto\Delta E^{3/2},
    \label{Eq10: Phase Mixing Rate}
\end{equation}
which is constant in the isochrone potential. More massive satellites have larger velocity and energy dispersion, which leads to larger radial phase mixing rates. Accreted debris phase-mixes in the host potential, progressively erasing its initial coherence and producing the chevron-like patterns seen in radial phase space \citep{Quinn_1984, Helmi_White_1999, Gomez_Helmi_2010, Gomez_2010}. For a given evolution time, we expect to observe better-mixed 2D radial distributions and thus more Gaussian-like, unimodal $f(v_{r})$ for massive satellites. Such a trend aligns with what we found in N-body simulations.

\subsection{Test-particle Simulations}
\label{Sec4.2: Test-particle Simulations}

We also run test-particle simulations to demonstrate the trend, in addition to the analytical derivation. Following \citet{Quinn_1984}, the host galaxy is modeled using a rigid isochrone potential with a virial mass of $M=1\times10^{12}~M_{\odot}$ and a scale length of $b_{\rm iso}=5~{\kpc}$. The satellite galaxy is represented using the same setups as the N-body simulations in Section~\ref{Sec2.1: Model Setups}, with a stellar disk and a DM halo. For simplicity, we fix $\theta_{i}=0$ and $b=0$ (the satellite's disk is coplanar with the mid-plane of the host galaxy and on a radial orbit), and run the simulations for $10~$Gyr.

Figure~\ref{Figure 5: Illustration of Radial Phase Mixing Sequences} shows the 2D distributions in radial phase space at the final snapshot. In the absence of dynamical friction, satellite particles retain their original orbital extents with large apocenter radii, so a solar-circle cut does not reproduce the features seen in the N-body simulations. Nevertheless, the qualitative trend with mass ratio remains consistent. The middle panel shows the DM distribution for a satellite with $m/M=1/5$, revealing several coherent chevron structures at $t=10~\mathrm{Gyr}$. In contrast, the right panel, for a more massive satellite ($m/M=1$), shows that these chevrons are more thoroughly mixed at the same epoch. Therefore, we expect $f(v_{r})$ to become unimodal for more massive satellites when a specific radial range cut is applied, particularly in the central regions of the host galaxy. We omit a detailed comparison of the stellar distributions for these two cases, as the conclusions are similar.

The test-particle simulations are consistent with the analytical derivation. Because the DM component is more extended and diffuse than the stellar disk, it phase-mixes faster in radial phase space, as shown in the left and middle panels of Figure~\ref{Figure 5: Illustration of Radial Phase Mixing Sequences}. As the satellite mass decreases, phase mixing slows and the chevrons persist longer. In this test-particle picture, one would therefore expect the stellar distribution to remain bimodal while the DM distribution becomes unimodal first. The N-body simulations show the opposite behavior (Population~II), which requires another mechanism to explain.

\subsection{Impacts of Dynamical Friction}
\label{Sec4.3: Impacts of Dynamical Friction}

\begin{figure*}[t]
\centering
\includegraphics[width=\textwidth]{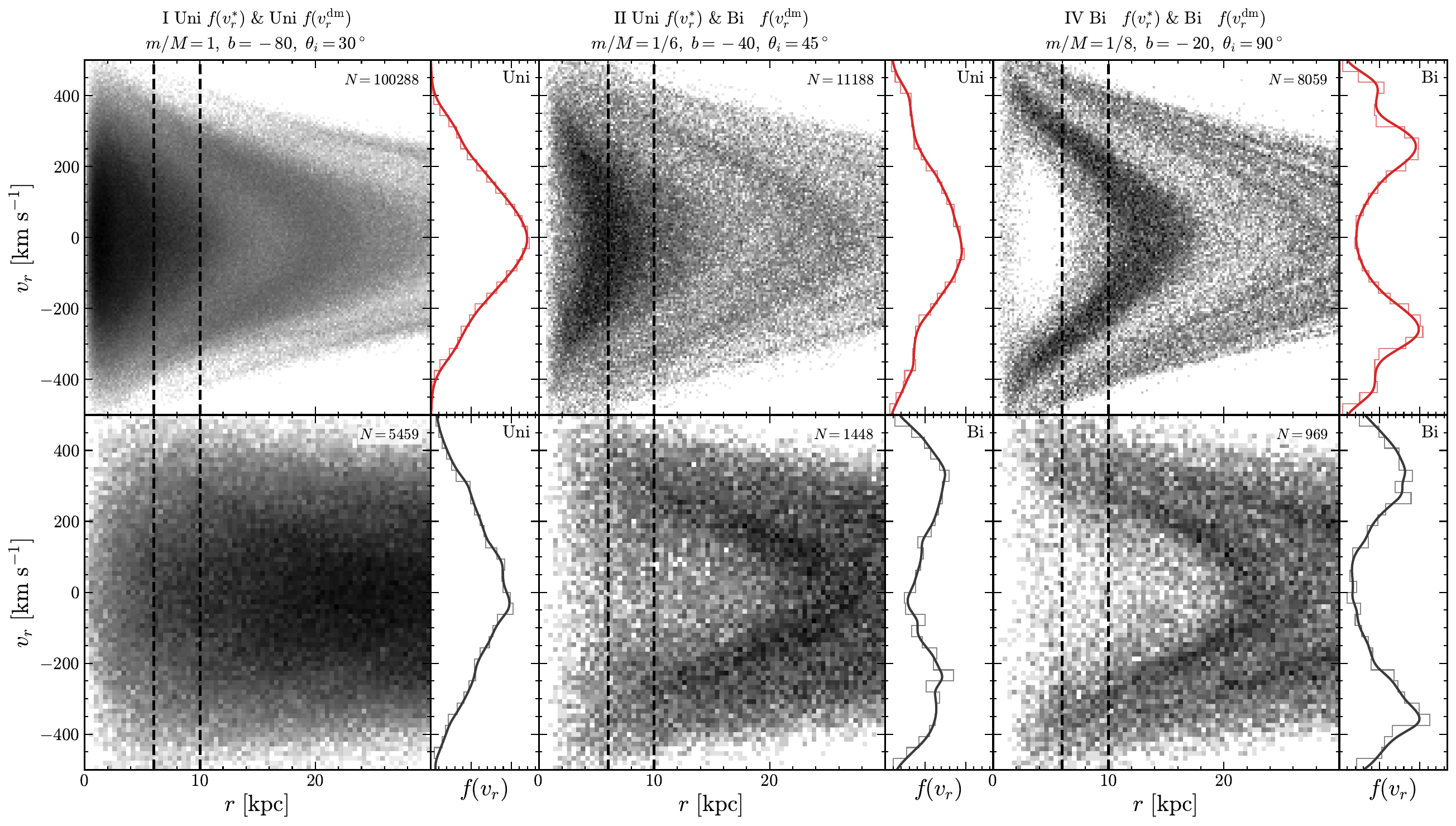}
\caption{Radial phase space number density of the accreted stellar (upper) and DM (lower) particles, and the radial velocity distributions $f(v_r)$ of the particles in the solar-circle (side panels), for example galaxies of Populations I (left), II (middle), and IV (right). The vertical dashed lines mark the radial range of the solar-circle. The number in the upper right corner of each panel is the number of particles in the solar-circle used to compute $f(v_r)$.}
\label{Figure 7: Radial chevrons in N-body}
\end{figure*}

\begin{figure*}[t]
\centering
\includegraphics[width=\textwidth]{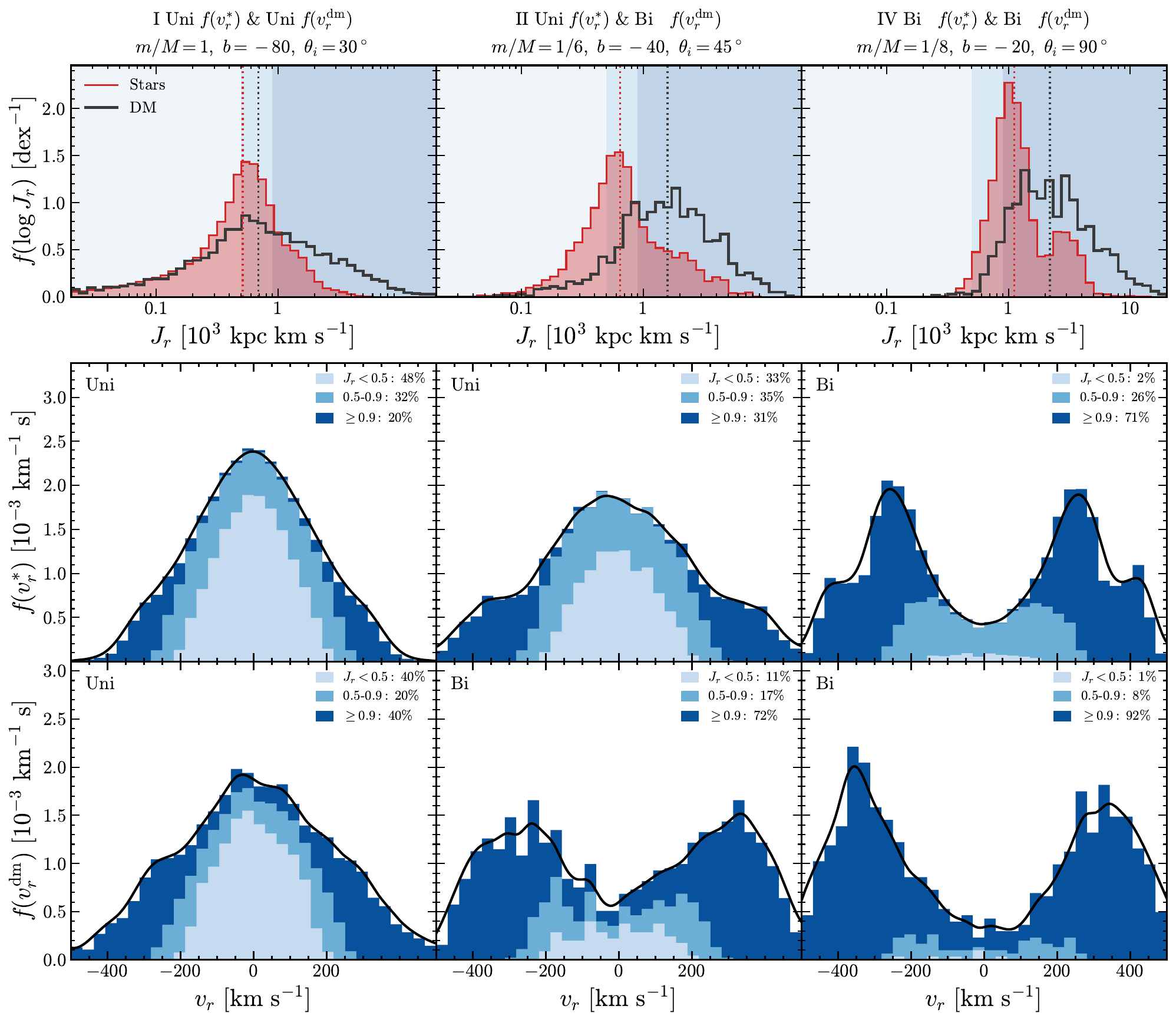}
\caption{Radial action distributions (top row) and the stacked radial velocity distributions of the stars (middle row) and DM (bottom row) for example galaxies of Populations I (left), II (middle), and IV (right). The colored bands mark the $J_r$ ranges $J_r<0.5$, $0.5\leq J_r<0.9$, and $J_r\geq0.9$ (in $10^3$~kpc~km~s$^{-1}$), and the vertical dotted lines in the top row mark the medians. The black lines show the smoothed distributions used for the classification.}
\label{Figure 8: Comparison of Radial Action Distributions}
\end{figure*}

\begin{figure*}[t]
\centering
\begin{minipage}[t]{0.49\textwidth}
        \centering
        \includegraphics[width=\columnwidth]{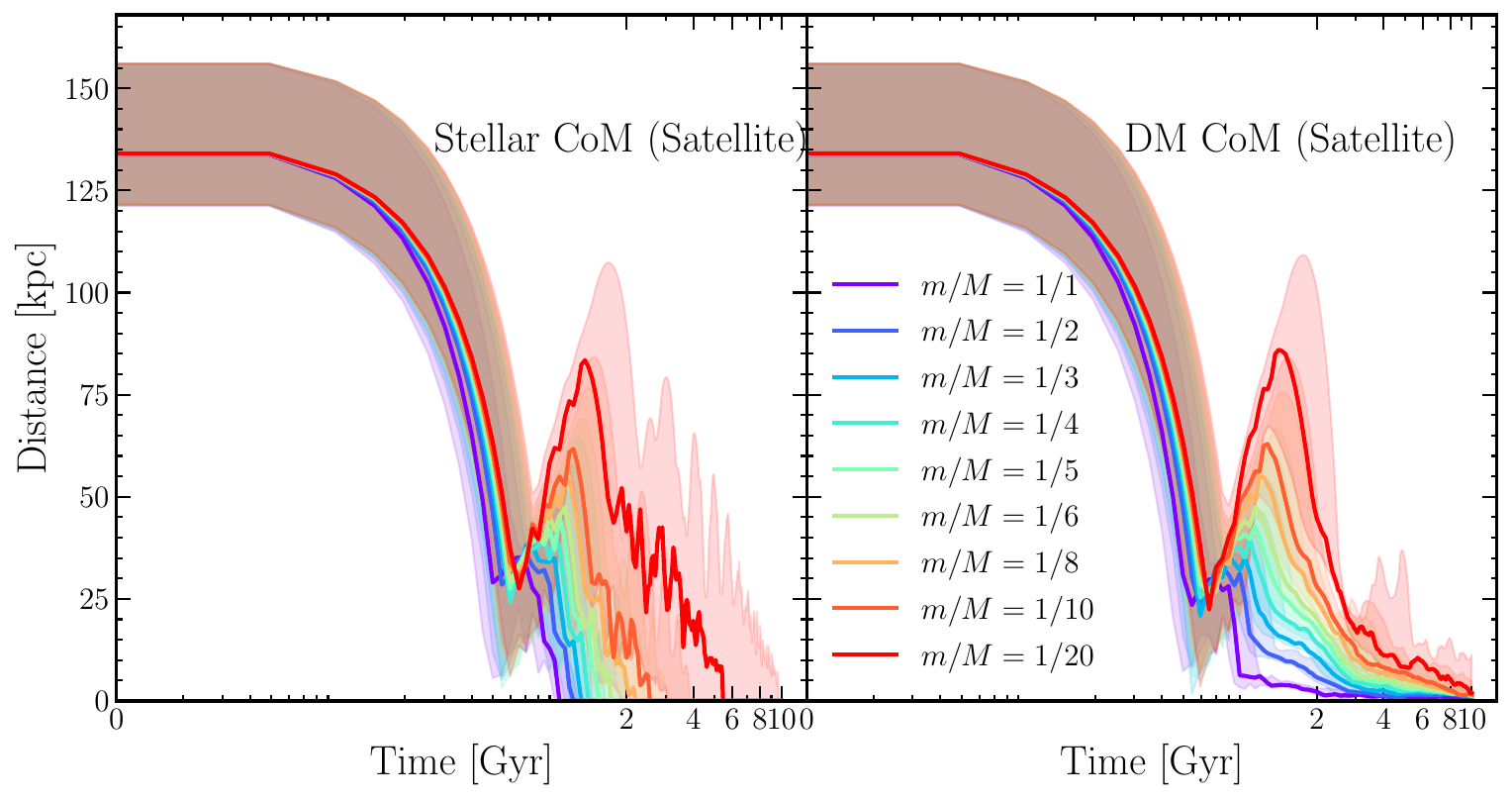}
    \end{minipage}
    \hfill
    \begin{minipage}[t]{0.49\textwidth}
        \centering
        \includegraphics[width=\columnwidth]{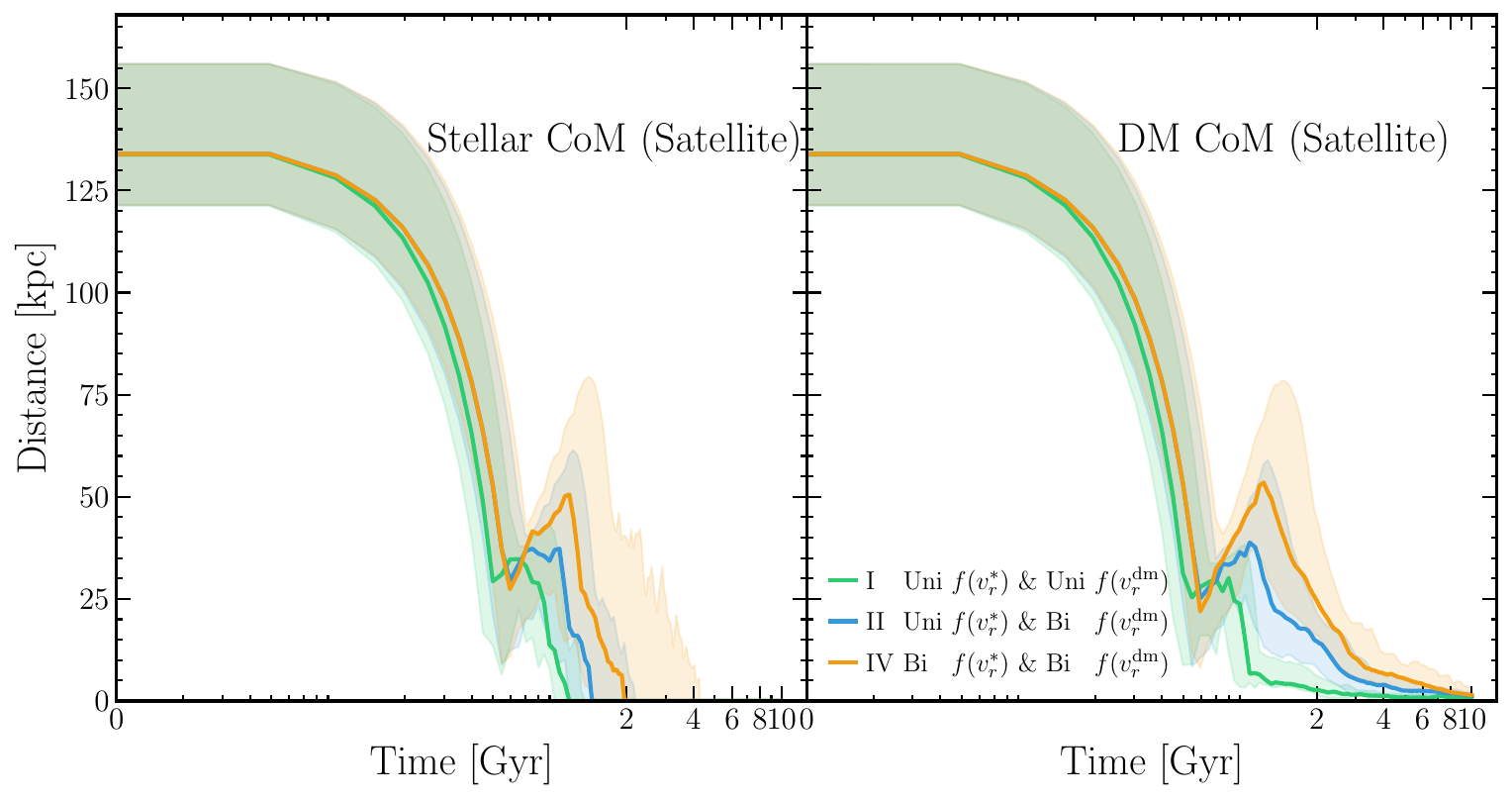}
    \end{minipage}
\caption{Distance between the center of mass (CoM) of the accreted satellite and the host galaxy center as a function of time. Left: colored by satellite-to-host mass ratio $m/M$; Right: colored by the population classification defined in Section~\ref{Sec3.1: Bias between Radial Velocity Distributions of Stars and DM}. The solid lines and shades represent the medians and 16th--84th percentiles calculated for different $m/M$ and populations,  respectively.}
\label{Figure 9: Distance Evolution of Different Simulations}
\end{figure*}

We apply a radial range cut of $r\in[6,10]~{\kpc}$ to both stellar and DM particles. In certain cases, a bimodal $f(v_{r})$ may be observed even when the chevrons are well mixed. As illustrated in Figure~\ref{Figure 6: Chevrons with Different Radial Action}, for particles with small radial action $J_{r}$, the caustics and a minor fraction of particles on the chevron arms lie within the solar-circle, resulting in a narrow, Gaussian-like $f(v_{r})$. Conversely, for particles with larger $J_{r}$, a larger number of particles on the arms are included. Consequently, the distribution broadens and, for sufficiently large $J_{r}$, exhibits two separate peaks. We select three representative simulations, one each from Populations~I, II, and IV, and show their radial phase space distributions and radial velocity distributions in Figure~\ref{Figure 7: Radial chevrons in N-body}. This figure confirms the arguments above and suggests that the shapes of $f(v_{r})$ remain nearly unchanged, unless we move the radial range cut to much larger radii.

We also use these three example galaxies to compare the radial action distributions $f(\log J_{r}^{\ast})$ and $f(\log J_{r}^{\mathrm{dm}})$ in the solar-circle, as shown in Figure~\ref{Figure 8: Comparison of Radial Action Distributions}. For Population~I, which exhibits unimodal $f(v_{r}^{\ast})$ and $f(v_r^{\mathrm{dm}})$, both $f(\log J_{r}^{\ast})$ and $f(\log J_{r}^{\mathrm{dm}})$ peak at low $J_{r}$, although the DM distribution shows a clear relative excess at high $J_{r}$. For Population~II, characterized by unimodal $f(v_{r}^{\ast})$ and bimodal $f(v_r^{\mathrm{dm}})$, $f(\log J_{r}^{\ast})$ shifts slightly toward higher $J_{r}$ while maintaining its overall shape, whereas $f(\log J_{r}^{\mathrm{dm}})$ shifts significantly to higher $J_{r}$, explaining the earlier emergence of bimodality in $f(v_r^{\mathrm{dm}})$. Finally, for Population~IV, where a larger fraction of both stellar and DM particles possess higher $J_{r}$, both $f(v_{r}^{\ast})$ and $f(v_r^{\mathrm{dm}})$ become bimodal. The lower two rows of Figure~\ref{Figure 8: Comparison of Radial Action Distributions} show the corresponding stacked radial velocity distributions. The DM debris contains more high-$J_r$ particles than the stellar debris. Therefore, as the mass ratio decreases, $f(v_r^{\mathrm{dm}})$ becomes bimodal first.

We now investigate the dependence of $f(\log J_{r})$ on merger parameters. Although the radial action is an adiabatic invariant for quasi-periodic orbits, it can change during a merger through dynamical friction and violent relaxation \citep[e.g.,][]{Binney_2008}. The Chandrasekhar dynamical-friction formula \citep{Chandrasekhar_1943, Binney_2008}
\begin{equation}
    \frac{\mathrm{d} v}{\mathrm{d} t}=-\frac{4 \pi G^2 m \rho(<v)}{v^2} \ln \Lambda \propto m.
    \label{Eq11: Chandrasekhar dynamical friction}
\end{equation}
indicates that the orbital decay of more massive satellites is faster, and consequently their debris sinks into the central regions of the host galaxy more rapidly and is dominated by low-$J_{r}$ particles. 

To verify this, we calculate the distance between the center of mass (CoM) of the satellite, computed separately for the stellar and DM components, and the host galaxy center. The left panel of Figure~\ref{Figure 9: Distance Evolution of Different Simulations} shows that, for both stellar and DM components, more massive satellites sink to the center of the host galaxy faster, consistent with this expectation. This dependence on satellite mass explains the population trends shown in the right panel of Figure~\ref{Figure 3: Population Transition}. For the most massive satellites ($m/M \gtrsim 1$ and some with $m/M=1/2$), dynamical friction is sufficiently strong to drag both stellar and DM debris to low $J_{r}$, producing Population~I. For the least massive satellites ($m/M \lesssim 1/8$), dynamical friction is too weak to remove substantial radial action from either component within $10~\mathrm{Gyr}$, and consequently both stars and DM remain on high-$J_{r}$ orbits, producing bimodal $f(v_{r})$ (Population~IV). The dependence on impact parameter follows the same logic: smaller $|b|$ corresponds to more radial orbits with larger initial $J_{r}$, such that the solar-circle cut is more likely to intersect chevron arms and produce bimodal distributions, explaining the slight enhancement of Population~IV at small $|b|$ in the left panel of Figure~\ref{Figure 3: Population Transition}. In the intermediate regime ($1/6 \lesssim m/M \lesssim 1/2$), the bias instead depends on the strength of differential dynamical friction and tidal stripping between the stellar and DM components \citep[e.g.,][]{Smith_2016, Arias_2026}.

\begin{figure*}[t]
\centering
\includegraphics[width=\textwidth]{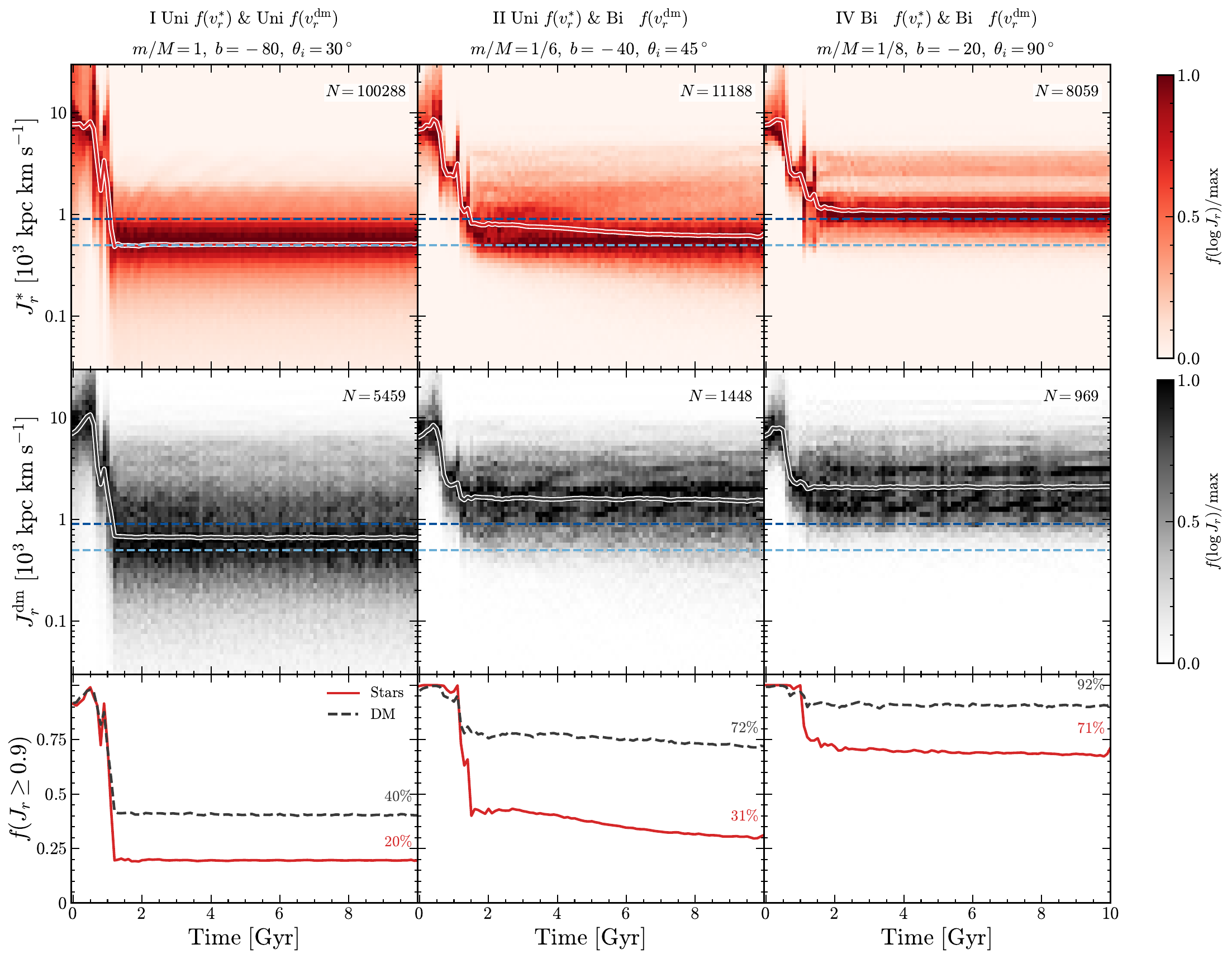}
\caption{Time evolution of the radial action of the stellar (top row) and DM (middle row) debris for example galaxies of Populations I (left), II (middle), and IV (right). Each time column is normalized to its maximum, and the solid lines show the median at each snapshot. The particles are those in the solar-circle at the final snapshot. The horizontal dashed lines mark the $J_r$ boundaries used in Figure~\ref{Figure 8: Comparison of Radial Action Distributions}. The bottom row shows the evolution of the fraction of particles with $J_r\geq0.9\times10^3$~kpc~km~s$^{-1}$.}
\label{Figure 10: Radial action evolution}
\end{figure*}

The right panel of Figure~\ref{Figure 9: Distance Evolution of Different Simulations} shows the distance evolution colored by population. For Population~II, the stellar component has reached smaller radii than the DM component by the end of the simulation. Because the stellar disk is more concentrated than the diffuse DM halo, its center of mass sinks faster during the merger and goes through more pericenter passages, such that stellar debris loses energy and angular momentum more rapidly and settles at lower $J_{r}$. Tracing particles in the solar-circle at the final snapshot back in time shows how these distributions form. Figure~\ref{Figure 10: Radial action evolution} presents the radial action evolution of the stellar and DM debris in the example galaxies. The stellar debris generally loses more radial action than the DM debris, leaving more high-$J_r$ particles in the DM debris. Additionally, for less massive satellites, these extra pericenter passages slightly delay the settling of the stellar radial action relative to that of the DM, whose radial action changes only slowly during its gentler orbital decay. Therefore, the solar-circle cut still intersects the chevron arms and yields a bimodal $f(v_{r}^{\mathrm{dm}})$. When a radial cut around the solar-circle is applied, the stellar sample is therefore dominated by low-$J_{r}$ particles and retains a unimodal $f(v_{r})$, whereas the DM sample still contains a significant high-$J_{r}$ tail and exhibits bimodality. This resolves the apparent contradiction with the test-particle simulations: although the more extended DM would phase-mix faster in the absence of dynamical friction, dynamical friction causes the stars to settle at lower $J_{r}$, such that the DM distribution becomes bimodal while the stellar distribution remains unimodal in the full N-body simulations. This argument also explains why Population III is rare in our simulations. We note that this differential sinking depends on the assumed satellite structure: our model assigns the satellite the same disk mass fraction as the Milky Way, such that the contrast between the concentrated stellar disk and the extended DM halo may be larger than in DM-dominated dwarf progenitors.

\subsection{Limitations}
\label{Sec4.4: Limitations}

Our N-body simulations adopt deliberately idealized merger setups. The satellite is initialized at a fixed position, $\boldsymbol{p_0}=(125~{\kpc}, b\cos\theta_{i}, b\sin\theta_{i})$, with a fixed incident velocity $\boldsymbol{v_{0}}=(-100, 0, 0)~${\kms}, corresponding to a limited range of orbital circularity, $\lambda\in[-0.4,0.4]$ (Section~\ref{Sec2.1: Model Setups}). The weak dependence of the population fractions on the impact parameter $b$ and the inclination angle $\theta_{i}$ (Figure~\ref{Figure 3: Population Transition}) therefore likely reflects this restricted setup of GES-like mergers. More tangential orbits or a different pericentric distance would change the initial $J_{r}$ content of the debris and could shift the boundaries between populations. Nevertheless, we expect the mass-ratio trend to persist, because both the radial phase-mixing rate and the dynamical-friction strength scale with the satellite mass. A systematic exploration of the orbital parameter space requires a substantially larger suite of simulations, which we leave to future work.

In addition, each satellite is modeled with the same components and disk mass fraction as the Milky Way, with its size and particle number scaled by $(m/M)^{1/3}$ and $m/M$, respectively \citep{Chen_2026}. Since the Population~II phenomenon relies on the differential sinking of the concentrated stellar disk relative to the diffuse DM halo (Section~\ref{Sec4.3: Impacts of Dynamical Friction}), the prominence of Population~II is conditional on this structural assumption: for more DM-dominated progenitors, the contrast between the stellar and DM $J_{r}$ distributions would weaken, and the intermediate mass-ratio window could narrow or shift. The unimodal--bimodal bias itself is nevertheless generic, as it stems from the different radial phase-mixing histories of the two components rather than from the detailed satellite structure. 

\section{Conclusion}
\label{Sec5: Conclusion}

In this work, we identify an important limitation in tracing the local DM velocity distribution using accreted stars. Based on 693 N-body simulations from \citet{Chen_2026}, we explore the origin of this limitation through extensive analytical calculations and test-particle simulations. Additionally, we evaluate two methods proposed in S26 and Z26 to correct the bias between stellar and DM velocity distributions. Furthermore, leveraging the properties of $f(v_{r}^{\ast})$, we report an upper mass ratio limit for the GES merger.

Our main results are as follows:
\begin{itemize}

\item {For GES-like mergers with intermediate satellite-to-host mass ratios ($1/6 \lesssim m/M \lesssim 1/2$), the radial velocity distribution of accreted stars $f(v_{r}^{\ast})$ in the solar-circle is often unimodal, while that of the accompanying DM $f(v_{r}^{\mathrm{dm}})$ is bimodal. This shape mismatch affects roughly one third of our simulation suite and represents a fundamental limitation of using stellar tracers to infer the local DM velocity distribution, thereby violating the assumptions underlying previous correction methods. Consequently, the S26 velocity-dispersion boost and the Z26 Gaussian convolution cannot recover the bimodal DM shape from a unimodal stellar distribution.
}

\item {The unimodal--bimodal bias originates from the different radial phase mixing histories of stars and DM. Chevron structures in the radial phase space $(r,v_r)$ are the wrapped signatures of radial phase mixing, and the radial action distribution $f(J_r)$ determines whether a given radial cut yields unimodal or bimodal $f(v_r)$. Because the Chandrasekhar dynamical-friction force scales with satellite mass $m$, more massive satellites sink faster and drag both stellar and DM debris to low $J_r$, producing Population~I. Less massive satellites retain high-$J_r$ orbits in both components, producing Population~IV. In the intermediate regime, dynamical friction is strong enough to settle the more concentrated stellar disk to low $J_r$ but not the diffuse DM halo, so stellar debris remains unimodal while DM retains a high-$J_r$ tail and becomes bimodal. 
}

\item {The radial velocity distribution of GES stars in the solar neighborhood has been observed to be bimodal \citep[e.g.,][]{Necib_2019, Wu_2022, Zhu_2024}. In our simplified single-merger model, bimodal stellar distributions occur preferentially at $m/M \lesssim 1/8$, whereas $m/M \gtrsim 1/2$ produces unimodal stellar distributions. The observed bimodality therefore sets an upper mass-ratio limit of $m/M \sim 1/3$ for the GES progenitor, consistent with those estimated by previous works \citep[e.g.,][]{Mackereth_2020, Kruijssen_2020, Naidu_2021, Lane_2023, Orkney_2026, R.Rodriguez-Cardoso_2026}.
}

\end{itemize}

These findings highlight that the similarity between the velocity distributions of accreted stars and DM cannot be taken for granted, even for debris accreted from the same luminous satellite. When constructing the local DM velocity distribution from observed accreted stars, the effects of radial phase mixing and dynamical friction must be carefully considered, particularly for mergers with intermediate $m/M$. Additionally, it is worth noting that such a bias and our constraint on the mass ratio between the GES progenitor and the Milky Way may depend on the satellite's orbital configuration and structural model, as discussed in Section~\ref{Sec4.4: Limitations}. A better understanding of the dynamical processes during a merger could help mitigate some of the bias in the future.

\appendix
\section{\texorpdfstring{Scaling Factor as a Function of Mass Ratio}{Scaling Factor as a Function of Mass Ratio}}
\label{App: R0 scaling}
\begin{figure}[t]
\centering
\includegraphics[width=\linewidth]{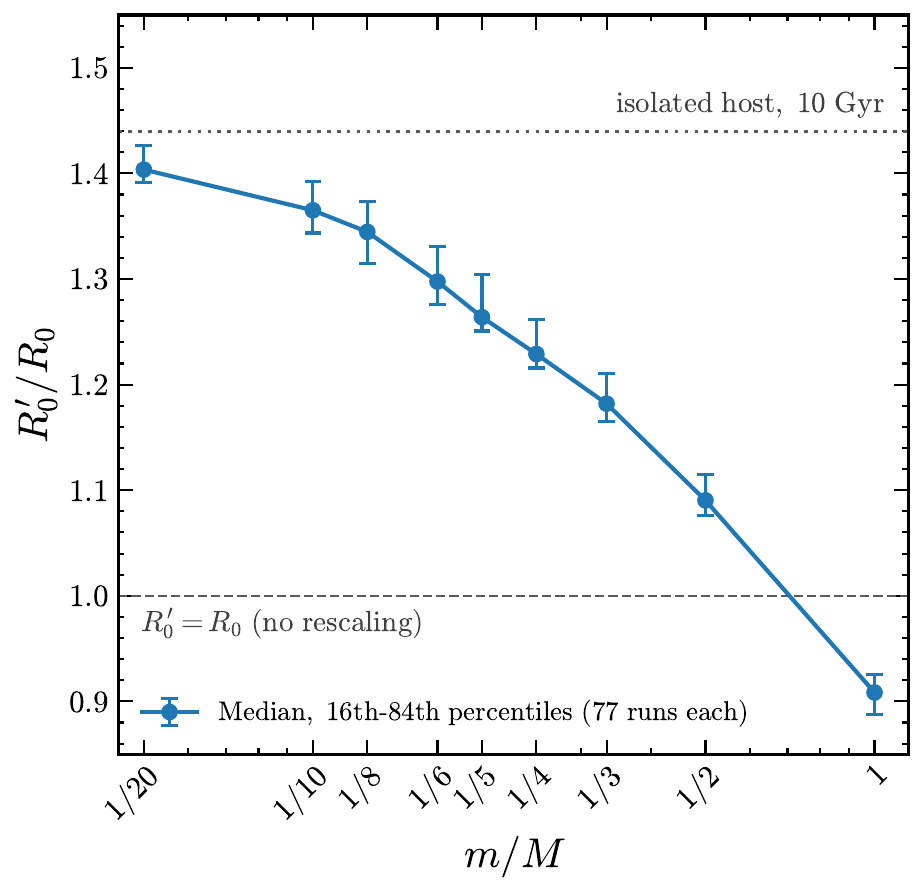}
\caption{$R_0'/R_0$ as a function of $m/M$ for all 693 galaxies at the final snapshot. The points show the median, and the error bars are the 16th--84th percentiles of the 77 galaxies at each $m/M$. The dotted line marks the isolated host at 10~Gyr, and the dashed line marks $R_0'=R_0$. The $x$-axis is logarithmic, as in Figure~\ref{Figure 3: Population Transition}.}
\label{Figure 11: R0'/R0 as a function of m/M}
\end{figure}

Figure~\ref{Figure 11: R0'/R0 as a function of m/M} shows $R_{0}^{\prime}/R_{0}$ at the final snapshot for all 693 simulations. Generally, it varies linearly with $m/M$, while we use a logarithmic $x$-axis for clarity. A more massive satellite adds more mass to the inner region of the host, so the enclosed mass $M_{0}$ is reached at a smaller radius and $R_{0}^{\prime}$ decreases with increasing $m/M$. As $m/M$ decreases, $R_{0}^{\prime}$ approaches that of the isolated host.

\section*{Acknowledgments}
\label{Acknowledgement}
H.Z. is supported by the T.D. Lee Scholarship and the China Scholarship Council (CSC). The research presented here: is partially supported by the National Natural Science Foundation of China under grant Nos. 12625301, 12533004, 11773052; by China Manned Space Program with grant no. CMS-CSST-2025-A11; by the “111” Project of the Ministry of Education of China under grant No. B20019; and by Office of Science and Technology, Shanghai Municipal Government with grant Nos. 24DX1400100 and ZJ2023-ZD-001. This work made use of the Gravity Supercomputer at the Department of Astronomy, Shanghai Jiao Tong University.


\bibliography{TracingDM}
\bibliographystyle{aasjournalv7}
\end{document}